\documentclass[%
 reprint,
 amsmath,amssymb,amsfonts,
 aps,
pra,
 floatfix,
 longbibliography
]{revtex4-2}
 
\usepackage[utf8]{inputenc}
\usepackage[pdftex]{graphicx} \graphicspath{{}}
\usepackage{float} \usepackage{color}
\usepackage[pdftex,colorlinks=true]{hyperref}
\usepackage{subfigure}
\usepackage{comment}
\hypersetup{
  colorlinks=true,
  linkcolor=blue,
  citecolor = blue,
  urlcolor=blue,
}
\usepackage[utf8]{inputenc}
\usepackage{amsmath}

\newcommand{\non}{\nonumber}
\newcommand{\beq}{\begin{equation}}
\newcommand{\eeq}{\end{equation}}
\newcommand{\bea}{\begin{eqnarray}}
\newcommand{\eea}{\end{eqnarray}}
\usepackage{mathtools}

\DeclarePairedDelimiterX\braket[2]{\langle}{\rangle}{#1 \delimsize\vert #2}
\DeclarePairedDelimiterX\expval[3]{\langle}{\rangle}{#1 \delimsize\vert #2  \delimsize\vert #3}
\DeclarePairedDelimiterX\proj[2]{\delimsize\vert#1\rangle}{\langle#2\delimsize\vert}{ }
\usepackage{siunitx}
\usepackage{pifont}

\usepackage{tikz}

\usepackage[dvipsnames]{xcolor}

\begin{document}

\title{Interacting Bosons in Moir\'e Hexagonal Optical Lattices}
\author{Ganesh C. Paul}
\affiliation{Institut f\"{u}r Mathematische Physik, Technische Universit\"{a}t Braunschweig, D-38106 Braunschweig, Germany}
\date{\today}

\begin{abstract}
We study moir\'e lattice formed from two hexagonal layers in cold atomic platform.
We show that interacting bosons in these lattices present a rich and highly non-trivial ground-state 
physics due to the interplay between inter- and intra-layer hopping and interactions. In absence of interaction, almost all the bands can be flattened arbitrarily by changing gaussian width of the inter-layer coupling. The ground state is determined using cluster Gutzwiller approach where suitable site clusterization turns out to play important role.
Clusterization results in a different variety of various Mott-like phases characterized by typically different 
occupations of the clusters. Different peculiar Bose-glass like phase appears in a clean periodic lattice where particles can 
freely move within a bundle of sites which remain, for any practical purposes, disconnected from the rest of the sites.
Increasing the fraction of superfluid sites can suppress global superfluidity and drive the system toward a BG-like phase, a distinctive feature of hexagonal moiré lattices.
Multiple insulator-superfluid transition can take place by varying inter-layer coupling or inter-layer interaction.
\end{abstract}

\maketitle
\section{Introduction}
Study of twisted bilayer graphene has been at the center of condensed matter research for the last decade~\cite{bistritzer2011moire, andrei2020graphene,tarnopolsky2019origin}. Many novel phases have been experimentally observed including the observation of anomalous 
supercondutivity~\cite{cao2018a,yankowitz2019,oh2021,yankowitz2019tuning} and insulating behavior~\cite{cao2018correlated,codecido2019correlated,nuckolls2020strongly,cao2020tunable}. 

Ultracold atoms in optical potentials have emerged as a suitable platform to study twisted-bilayer systems~\cite{gonzalez2019cold, salamon2020simulating,luo2021spin,lee2022emulating,madronero2023dynamic,paul2023particle,wan2026fractal}. In particular, twisted-bilayer square and hexagonal lattices have been theoretically proposed by encoding the two layers in two coupled internal atomic states, thereby exploiting the synthetic dimension~\cite{gonzalez2019cold}. This approach has recently been demonstrated experimentally using Bose–Einstein condensates loaded into spin-dependent optical lattices~\cite{meng2023atomic}. Optical-lattice platforms offer exceptional control over the microscopic parameters governing the system, including interparticle interactions, hopping amplitudes, and lattice geometry. This level of control provides an ideal setting for exploring the properties of interacting particles in twisted potentials. Although there are several works of twisted bilayer system in ultracold atoms using square lattice~\cite{wan2026fractal,zeng2025interaction,paul2023particle} but similar set-up with hexagonal geometry is less explored~\cite{sui2025topologically}. 

The ground state of interacting bosons in a clean periodic lattice exhibits either a superfluid or a Mott-insulating phase, depending on the chemical potential and hopping strength~\cite{greiner2002quantum}. The introduction of disorder or quasi-disorder can give rise to a distinct insulating phase, the Bose glass (BG) phase~\cite{fisher1989boson, lugan2007ultracold, fallani2007ultracold}. Unlike the Mott insulator, the Bose glass is characterized by a finite compressibility and the absence of long-range phase coherence. Very recently, Bose-glass physics has been investigated in twisted bilayer square lattices~\cite{paul2026interacting} and in quasiperiodic structures~\cite{johnstone2021mean,ciardi2023quasicrystalline,yu2024observing}, single-layer twisted potentials~\cite{johnstone2024weak}. These results highlight the rich interplay between twist geometry and interparticle interactions, motivating further investigations of correlated phases in twisted optical potentials with different lattice geometries, such as hexagonal lattices.

Motivated by this, in this paper, we investigate the ground-state properties of interacting ultra-cold bosons in 
a twisted-bilayer hexagonal optical lattice. In absence of interaction, all the bands can be flattened arbitrarily by controlling gaussian width of the inter-layer coupling.  Due to inhomogeneity of inter-layer tunneling in the moir\'e structure, the lattice splits into clusters of two sites, each one belonging to a 
different layer, which are connected by a significant inter-layer hopping and inter-layer interaction. We develop a specific Gutzwiller Ansatz that 
takes properly into account clusterization. Using this method, we show that the interplay between 
interactions and the twist-induced lattice clusterization results in a rich ground-state physics. Mott-like phases are 
characterized by a non-trivial dependence of the filling of the different clusters with the chemical potential, resulting typically 
in a density wave modulation. 
Bose-glass-like phases may occur in a periodic system due to the formation of mobility islands where particles may efficiently move around, but the islands are essentially disconnected from the rest of the lattice. 

Increase of the fraction of superfluid sites in the system can suppress the overall percolation and drive the system toward a BG-like phase, a distinctive feature of hexagonal moir\'e lattices. Different moir\'e clusters undergo the transition to superfluidity at distinct values of the chemical potential, reflecting the inherent inhomogeneity in the system. Consequently, a sequence of insulator–superfluid transitions emerges, giving rise to a remarkably rich phase diagram that can be controlled by tuning either the inter-layer coupling or the inter-layer interaction.

The paper is organized as follows. In Sec.~\ref{sec:Model} we introduce the model, the cluster Gutzwiller approach employed throughout the paper, as well as the percolation analysis. Section~\ref{sec:flat} is devoted to the analysis of flat bands in non-interacting system. Section~\ref{sec:int} deals with the various ground state phases in presence of interaction. Finally, in Sec.~\ref{sec:Conclusions} we summarize our conclusions.


\section{Model and Methods}
\label{sec:Model}

\begin{figure}[!htbp]
	\centering
	\includegraphics[width=0.49\textwidth, clip=true]{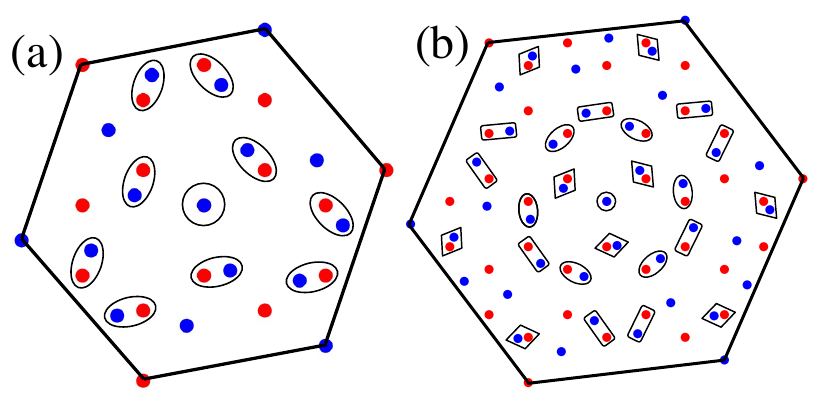}	 
	\caption{ Unit cell of hexagonal bilayer lattice with twist angle (a) $\theta(2,1)= 21.79^\circ$ and (b) $\theta(3, 2)= 13.17^\circ$. The different clusters are indicated with different forms. (a) Cluster $1$~(circle), and $2$~(oval) are characterized by different inter-layer couplings: $t_\perp$, $0.204 t_\perp$ respectively.
    (b) Cluster $1$~(circle), $2$~(rhombus), $3$~(oval) and $4$~(rectangle) are characterized by different inter-layer couplings:  $t_\perp$, $0.557 t_\perp$, $0.173t_\perp$, and $0.096 t_\perp$ respectively. The rest of the sites (which are not surrounded by any shape) are non-cluster (ncl) sites in both (a) and (b).}
	\label{unit32}
\end{figure}

We consider two layers of hexagonal optical lattices where one layer is twisted by an angle $\theta$ with respect to the other. A possible way of implementing 
such an optical potential, has recently been proposed theoretically in Ref.~\cite{gonzalez2019cold}. Bilayer optical potential with square lattice is realized experimentally in Ref.~\cite{meng2023atomic} where two different internal states are used to form two layers. Motivated by these works, we assume the bilayer structure is prepared using the synthetic dimension given by the two internal states, whereas a state-dependent potential results in the twisted-bilayer hexagonal geometry. For a hexagonal lattice, a moir\'e pattern is achieved  
for $\theta(m,n) = \frac{(n^2 + 4mn + m^2)}{(2(m^2 + mn + n^2))}$. Here, m and n are integers with no common factors. 
The system is characterized by the Hamiltonian:
The interacting Hamiltonian can be written as: 
\bea
H&=&-t \sum_{\alpha,<jj^{'}>}a_{\alpha, j}^\dagger a_{\alpha, j^{'}}-\sum_{\alpha,jj^{'}}t_\perp (j,j^{'})a_{\alpha, j}^\dagger a_{\bar{\alpha}, j^{'}}\non\\
&&+\frac{U}{2}\sum_{ \alpha, j}\hat a^\dagger_{\alpha, j} \hat a^\dagger_{\alpha, j} \hat a_{\alpha,j} \hat a_{\alpha,j} - \mu \sum_{\alpha,j}  a_{\alpha,j}^\dagger a_{\alpha,j}\non\\
&&+ \sum_{\alpha,jj^{'}} V_\perp(j,j^{'}) \,\hat a^\dagger_{\alpha, j} \hat a_{\alpha, j} \hat a^\dagger_{\bar{\alpha},j^{'}} \hat a_{\bar{\alpha},j^{'}}
\label{Ham}
\eea
where\, $a_{\alpha, j}(a^\dagger_{\alpha, j})$ is annihilation(creation) operator at site $j$ of layer $\alpha=(a,b)$. Here, inter-layer coupling $t_\perp (j,j^{'})$ characterizes the hopping between a site $j$ in layer 1 and site $j^{'}$ in layer 2. Distance dependent interlayer coupling and interlayer interaction have the following form: $t_\perp(j,j^{'})=t_\perp e^{-|R_{1j}-R_{2j^{'}}|^2/{4l_0^2}}$ and $V_\perp(j,j^{'})=V_\perp e^{-|R_{1j}-R_{2j^{'}}|^2/{2l_0^2}}$ where $l_0$ is the Gaussian width of the interlayer coupling and is measured in unit of lattice distance $a$.  Here, $\mu$ refers to the chemical potential in the system.

\subsection{Site clusterization}

The moiré structure arising from the twist between the two lattices, together with the Gaussian spatial dependence of the interlayer hopping, leads to a pronounced inhomogeneity in the interlayer coupling. Consequently, sites at different positions experience substantially different coupling strengths to sites in the opposite layer. In hexagonal bilayer, for many sites, the inter-layer hopping amplitude between a pair of neighboring sites, $i$ and $j$, denoted by $t_\perp(i,j)$, is significantly larger than the coupling to any other site in the opposite layer. In particular, the ratio between the hopping amplitudes to the nearest and next-nearest neighboring sites can differ by several orders of magnitude. Furthermore, for sufficiently small intra-layer hopping $t$, the inter-layer coupling $t_\perp(i,j)$ becomes the dominant energy scale.

In this regime, the two strongly coupled sites can, to a first approximation, be treated as an isolated cluster, effectively forming a two-site potential well. The ground state of a single particle confined to such a cluster is the symmetric superposition
$|\psi_0\rangle=(|i\rangle + |j\rangle)/\sqrt{2},$
with energy $E_0=-t_\perp(i,j)$. But this is only true for $t=0$ limit, and the intra-layer hopping connecting different clusters prevents this decoupling from being exact. Nonetheless, the resulting cluster structure provides an important starting point for understanding the ground-state properties of the interacting Bose gas in the twisted-bilayer hexagonal lattice just like the square bilayer case~\cite{paul2026interacting} as long as intra-layer hopping $t$ is much smaller compared to the inter-layer coupling $t_\perp(i,j)$.

We define a cluster $c$ as a pair of sites, $c_1$ and $c_2$, belonging to layers $1$ and $2$, respectively, for which the inter-layer hopping amplitude satisfies $t_\perp(c_1,c_2)>t_{\perp,\mathrm{cr}}.$
For commensurate twist angles, we choose the threshold $t_{\perp,\mathrm{cr}}=0.03t_\perp$. In the absence of such a threshold, a given site may be associated with more than one cluster, owing to its finite coupling to multiple neighboring sites in the opposite layer. Introducing $t_{\perp,\mathrm{cr}}$ allows us to identify the dominant inter-layer coupled pairs and construct a cluster configuration in which each site belongs to at most one cluster. Sites whose inter-layer coupling to all neighboring sites in the opposite layer falls below this threshold are not assigned to any cluster and are classified as non-clustered sites.

In addition to clustered (cl) sites, the periodic twisted-bilayer hexagonal lattice can contain sites whose inter-layer coupling to every neighboring site in the opposite layer is negligibly small, i.e., $t_\perp(i,j)<t_{\perp,\mathrm{cr}}$. These sites do not belong to any cluster and are referred to as non-clustered (ncl) sites. The presence of such ncl sites distinguishes the periodic twisted-bilayer hexagonal system from the twisted-bilayer square lattice, where ncl sites are absent for the commensurate twist angles $\theta(2,1)$ and $\theta(3,2)$. The presence of ncl sites alongwith cl sites in moir\'e hexagonal lattice enriches the ground state phase diagram. 
 
Now we introduce the
Gutzwiller-like ansatz $|\Psi\rangle =  |\Psi_{cl}\rangle \otimes |\Psi_{ncl}\rangle$. Clustered sites are denoted by $|\Psi_{cl}\rangle = \bigotimes_{c \in cl} |\rho_c^{cl}\rangle$, with 
$|\rho_c^{cl}\rangle = 
\sum_{n_1, n_2} g_c(n_1,n_2) |n_1\rangle_{c_1} |n_2\rangle_{c_2}$, where $g_c(n_1,n_2)$ is the amplitude of probability of finding $n_1$~($n_2$) particles in site $c_1$~($c_2$) of cluster $c$. Non-clustered sites are  described by $|\Psi_{ncl}\rangle = \bigotimes_{\alpha; j \in ncl} |\rho_{\alpha, j}\rangle$, with 
$|\rho_{\alpha j}\rangle = \sum_n f_{\alpha j}(n) |n\rangle_{\alpha j}$, where $f_{\alpha,j}(n)$ is the amplitude of probability of finding $n$ particles in the non-clustered site $j$ of layer $\alpha$. The coefficients fulfill the normalization conditions: $\sum_n |f_{\alpha j}(n)|^2 =\sum_{n_1,n_2} |g_c(n_1,n_2)|^2 =1$. 

The energy of an isolated cluster c is:
\begin{eqnarray}
&& \!\!\!\!E_{c} =  \sum_{n_1, n_2} 
\xi_c(n_1,n_2)\left |g_c\left (n_1,n_2 \right ) \right |^2  \\
&-& t_{\perp,c}\!\! \sum_{n_1, n_2} \!\!\!\left (\!\sqrt{n_1(n_2\!+\!1)}  \,  g_c^{*}(n_1,n_2) g_c(n_1\!-\!1,n_2\!+\!1)\!+\!\mathrm{c.c.} \!\right )\!,\non
\end{eqnarray}
where $\xi_c(n_1,n_2)=
\sum_{\sigma={1,2}} 
\epsilon(n_\sigma)+V_{\perp,c} n_1 n_2$
with $t_{\perp,c}$ and $V_{\perp, c}$ represents the inter-layer couplings and interactions respectively in the cluster. 

An isolated non-clustered site $(\alpha,j)$ has energy:
\beq
\tilde{E}_{(\alpha,j)}= \sum_{n } \epsilon(n) \left |f_{\alpha, j}(n)\right |^2
\eeq
with $\epsilon(n)=\frac{U}{2}n(n-1) -\mu n$.

As both the clusters and the non-clustered sites are connected via intra-layer and inter-layer hops, these hopping contributes to the total energy. Intra-layer hopping between neighboring clusters $c$ and $c'$ result in the energy $T_{c,c'}^{\mathrm{intra}}=-t\sum_\alpha (\phi_{\alpha,c_\alpha}^* \phi_{\alpha,c'_\alpha} +\mathrm{c.c.})$, where $c_\alpha$ and $c'_\alpha$ are nearest neighbors in layer $\alpha$. Here, $\phi_{\alpha,c_\alpha}$ is the superfluid order parameter at site $c_\alpha$. Inter-layer 
tunneling between sites of the nearby clusters $c$ and $c'$ results in the energy: $T_{c,c'}^{\mathrm{inter}}=-t_\perp(c_\alpha,c'_{\bar{\alpha}}) (\phi_{\alpha,c_\alpha}^*\phi_{\bar{\alpha},c'_{\bar{\alpha}}} + \mathrm{c.c})$. Similarly, the hopping between two neighboring ncl sites contributes to energy with $T_{(\alpha,i),(\alpha,j)}^{\mathrm{intra}} = -t \phi_{\alpha,i}^*\phi_{\alpha,j} + \mathrm{c.c}$, and   $T_{(1,i),(2,j)}^{\mathrm{inter}} = -t_\perp(i,j) \phi_{1,i}^*\phi_{2,j} + \mathrm{c.c}$. The 
intra and inter-layer hops between clustered and non-clustered sites result respectively $T_{(\alpha,c),(\alpha,j)}^{\mathrm{intra}}=-t \phi_{\alpha,c_\alpha}^*\phi_{\alpha,j}+\mathrm{c.c.}$, where 
$c_\alpha$ and $j$ are nearest neighbors, and 
$T_{(\alpha,c),(\bar{\alpha},j)}^{\mathrm{inter}}=-t_\perp(c_\alpha,j) (\phi_{\alpha,c_\alpha}^*\phi_{\bar{\alpha},j} + \mathrm{c.c.})$. Inter-layer interaction between non-clustered sites add to the energy: 
$
V_{(1,i),(2,j)}^{\mathrm{inter}} 
=
\sum_{i,j\in\mathrm{ncl}}
V_{\perp}^{ij}
\langle n_{1,i}\rangle
\langle n_{2,j}\rangle$
where
$\langle n_{\alpha,j}\rangle
=
\sum_n n|f_{\alpha,j}(n)|^2$.
We have neglected the interactions between different clusters which is extremely small compared to other energy scale present in the system. Hence the clusters are connected only via hopping and no interaction. 

In the previous expressions we have used:
$\phi_{\alpha,c\in \mathrm{cl}} \equiv \langle \hat a_{\alpha,c} \rangle$ and $\phi_{(\alpha, j)\in \mathrm{ncl}} \equiv \langle \hat a_{\alpha,j} \rangle$, which are determined from the Gutzwiller coefficients:
\bea
\phi_{1,c} &=& \sum_{n_1, n_2} \sqrt{n_1+1} \,\, g_c^{*}(n_1,n_2)g_c(n_1+1,n_2), \\
\phi_{2, c} &=&  \sum_{n_1, n_2}\sqrt{n_2+1} \,\, g_c^{*}(n_1,n_2)g_c(n_1,n_2+1), \\
\phi_{\alpha, j} &=& \sum_n \sqrt{n+1} \,\, f_{\alpha, j}^{*}(n) f_{\alpha, j}(n+1).
\eea
Adding up all the energy terms, we obtain the overall energy $E$, which we minimize to obtain the Gutzwiller coefficients 
$g_c(n_1,n_2)$ and $f_{\alpha,j}(n)$.


\subsection{Percolation analysis}

In the conventional Bose–Hubbard model on a periodic lattice, the superfluid (SF) phase is generally characterized by a non-vanishing mean-field order parameter, $\langle \hat a_j\rangle\neq 0$, and non-integer local occupation numbers, $\langle\hat n_j\rangle$, whereas the Mott-insulating (MI) phase is characterized by a vanishing order parameter and integer occupation at every lattice site. In twisted-bilayer hexagonal systems, however, the spatially inhomogeneous nature of the Gaussian inter-layer coupling gives rise to a much richer ground-state phase diagram. In particular, sites belonging to different clusters, as well as sites that are weakly connected to their neighboring sites, can exhibit substantially different local occupations and mean-field order parameters $\phi_{\alpha,s}$.

The inherent geometric inhomogeneity of the inter-layer coupling leads to a pronounced spatial variation of the local mean-field order parameter. While some sites are strongly coupled to their neighbors and acquire sizable mean-field amplitudes, others experience exponentially suppressed inter-layer couplings and consequently have negligibly small mean-field amplitudes. Such sites are effectively decoupled from the rest of the system on experimentally relevant timescales. To distinguish dynamically active sites from effectively decoupled ones, we introduce a threshold $(|\phi_{\alpha,s}|>0.05)$, assigning $S=1$ to sites with a significant mean-field amplitude and $S=0$ to those with a negligibly small amplitude. The precise threshold value is not crucial, as moderate variations do not affect the qualitative features of the phase diagram.

Within this classification, we define a Mott-like phase as a state in which every site has $S=0$ . In this regime, individual clusters exhibit integer filling, although different clusters may accommodate different integer numbers of particles, resulting in a density-wave (DW) insulating state. However, the spatially nonuniform intersite and intercluster couplings can also give rise to configurations in which some sites develop significant mean-field amplitudes $(S=1)$, while others remain effectively decoupled $(S=0)$. Neighboring $S=1$ sites can form isolated superfluid islands in which particles can move efficiently, even though these islands remain disconnected from the rest of the system by surrounding $S=0$ sites. Such configurations can arise for commensurate moir\'e angles, where the underlying twisted-bilayer hexagonal structure is periodic.

Following Refs.~\cite{niederle2013superfluid,hettiarachchilage2018local,johnstone2021mean}, we identify the superfluid phase in which the network of $S=1$ sites percolates across the system. Such percolation provides a criterion for efficient particle transport over macroscopic distances in a finite-size lattice, distinguishing an extended superfluid network from disconnected superfluid islands.

To characterize this connectivity, we construct a network by connecting nearest-neighboring $S=1$ sites, including both intra-layer and inter-layer neighbors. Two such sites are considered connected if the corresponding hopping amplitude exceeds $10^{-3}t_\perp$. Our results are independent of slight variations of this threshold. We then employ the Hoshen–Kopelman algorithm~\cite{hoshen1976} to determine whether there is at least one chain composed of $S=1$ sites that percolates from one end to the other end of the system.

To quantify the spatial extent and connectivity of the superfluid regions, we introduce two additional quantities, following Refs.~\cite{niederle2013superfluid,johnstone2021mean,paul2026interacting}. The superfluid fraction is defined as $F\equiv N_\phi/N$
where $N_\phi$ is the total number of sites with $S=1$, and $N$ is the total number of sites in both layers. We further define the percolating fraction as
$P\equiv N_{\mathrm{span}}/N$
where $N_{\mathrm{span}}$ denotes the number of $S=1$ sites belonging to a cluster that percolates across the system. These two quantities allow us to distinguish three different regimes. Mott-like insulating phases have $F=P=0$, whereas percolating SF phases are characterized by $F>0$ and $P>0$. In contrast, non-percolating phases with $F>0$ but $P=0$ gives $\langle S \rangle >0$ consist of disconnected superfluid regions where mobility is not possible throughout the system.

We refer to the latter regime as a Bose-glass-like (BG-like) phase, in which isolated superfluid islands are embedded in an insulating background. This terminology reflects the resemblance of these states to the Bose-glass phase of disordered Bose–Hubbard systems~\cite{fisher1989boson}. Strictly speaking, the conventional Bose glass is a compressible insulating phase without global superfluid coherence, whereas our classification is based on a Gutzwiller mean-field description. The resulting superfluid islands are spatially disconnected and particles are effectively localized, preventing efficient particle transport across the system on experimentally relevant timescales. Thus, our BG-like designation captures the essential dynamical feature of these states: the coexistence of locally mobile superfluid regions with global insulating behavior.


\section{Non-interacting system with flat bands}
\label{sec:flat}

\begin{figure}[!htbp]
	\centering
	\includegraphics[width=0.50\textwidth, clip=true]{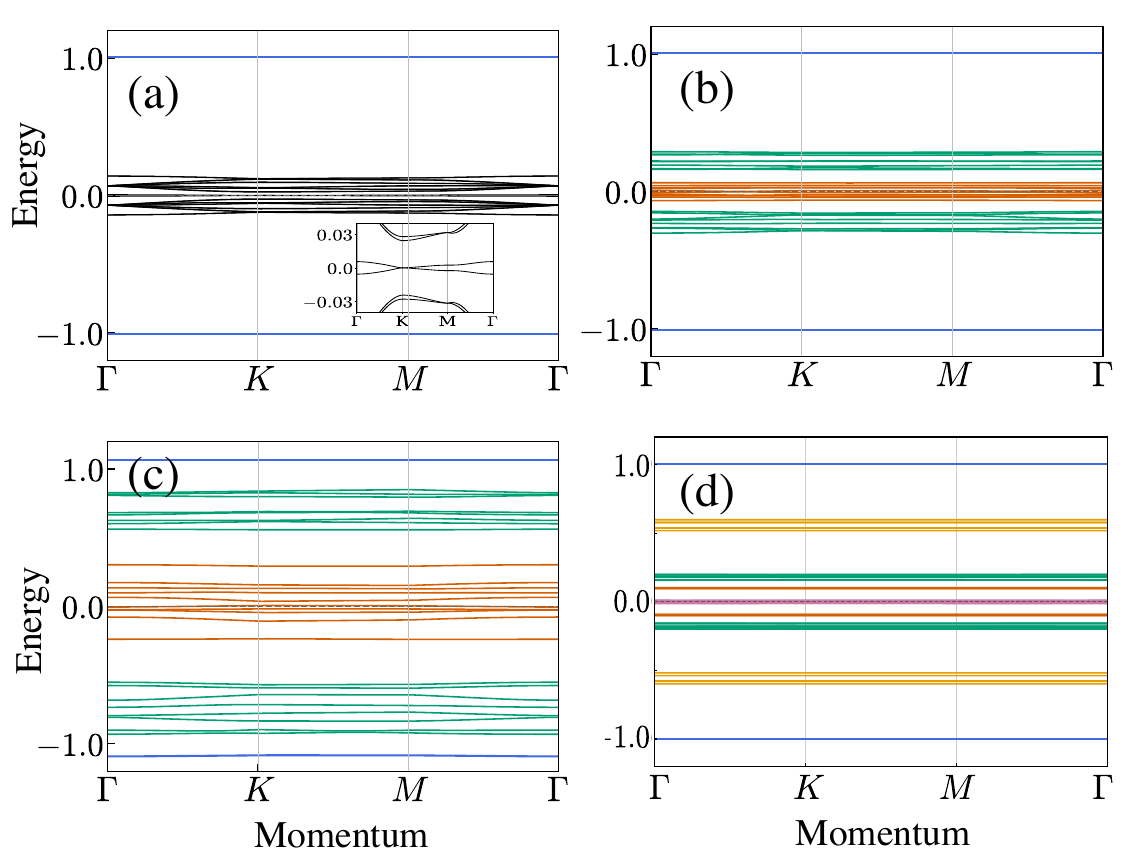} 
	\caption{Band structure along the high-symmetry path $\Gamma-X-M-\Gamma$ for twist angle $\theta=\theta(2,1)$ in (a)–(c) and $\theta=\theta(3,2)$ in (d). (a) For $l_0/a=0$ and $t=0.05$, showing the Dirac cone at the (K) point in the inset. (b) For a finite Gaussian width $l_0/a=0.15$ with $t=0.05$. (c) For $l_0/a=0.30$ and $t=0.1$, where the bands become nearly flat. (d) Flat-band structure for $l_0/a=0.15$ and $t=0.02$. In all panels, the quasi-flat bands near $E=\pm t_\perp$ are highlighted in royal blue. The inter-layer hopping is fixed at $t_\perp=1$.
	}
\label{band}
\end{figure}

The band structure for the non-interacting system with twist angle $\theta(2,1)=21.79^\circ$ and $\theta(3,2)=13.17^\circ$ are shown in fig.\ref{band}. Depending on strength of inter-layer coupling we can distinguish the sites in moir\'e lattice. For $\theta(2,1)$, the sites within circle and oval form are coupled with inter-layer coupling $t_\perp$ and $0.204 \, t_\perp$ respectively. They are termed as cl1, cl2 sites. These names will be more clear when we discuss results of interacting system. For $\theta(3,2)$, the sites within circle, rhombus, oval and rectangle shape feel inter-layer coupling $t_\perp$, $0.557 t_\perp$,  $0.173t_\perp$, and $0.096 t_\perp$ respectively. These sites are termed as cl1, cl2, cl3, cl4 sites. The sites which are not surrounded by any shape are termed as ncl sites.

For $l_0=0$, inter-layer coupling is present only between cl1 sites, two bands are almost flat with energies $\pm t_\perp$ while rest of the bands are around zero energy [fig.~\ref{band}(a)]. This is very similar to the twisted bilayer square lattice structure~\cite{paul2023particle}. The Dirac nature of the band remains intact at $K$ point as shown in inset of fig.~\ref{band}(a).
However, with the increase of $l_0$, many sites in one layer couple to sites in the other layer. The two bands still remains almost flat with energies $\pm t_\perp$, as indicated by royal blue in fig.~\ref{band}(b). The cl2 sites form bands around $\pm 0.204 \, t_\perp$ (shown in bluish green). The ncl sites form bands with energy near zero, as shown by vermillion lines in fig.~\ref{band}(b)].
With further increasing the width of gaussian inter-layer coupling ($l_0/a=0.30$), all the bands get flattened as shown in fig.~\ref{band}(c). With increasing Gaussian width, the energy gaps between bands associated with different clusters decrease. This is peculiarity of the moir\'e structure where enhancing gaussian width of inter-layer coupling, one can tune the flatness of the bands very easily. However, strong inter-layer coupling of gaussian type structure kills the formation of Dirac cone at $K$ point. 

Different sites with different inter-layer coupling form a group of bands as depicted in fig.~\ref{band}(d). The cl1 sites form flat bands at energy around $E=\pm1$ as shown by royal blue bands in fig.~\ref{band}. The cl2, cl3, cl4 sites form bands with energy lying within the following range: $0.51<E<0.58$,  $0.15<E<0.20$, $0.09<E<0.11$ respectively. These bands are indicated by light orange, green, and dark orange curves respectively in fig.~\ref{band}(d). All of these bands are almost flat for small value of intra-layer hopping $t$ and these bands get very little dispersive with the rise of the strength of t. The energy gap between the bands formed by the same group of cluster sites increases with the growth of t. For example, with $t=0.05$, these cluster sites form bands with energy lying between: $0.46<E<0.62$,  $0.15<E<0.25$, $0.09<E<0.12$ respectively. The ncl sites which are coupled by negligibly small inter-layer hopping form bands near zero energy (shown by pink color bands in fig.~\ref{band}(d)). The fact that different sites with different inter-layer hopping for group of bands within a specific energy range plays a crucial role in determining ground state phase diagram in presence of interaction.

\section{Effect of interaction}
\label{sec:int}

For the bilayer hexagonal lattice with twist angle $\theta(3, 2)$, unit cell contains 76 sites. Corresponding unit cell is shown in fig.~\ref{unit32}(b). The sites are considered within a cluster if the inter-layer coupling $> 0.03 t_\perp$. Cl1, cl2, cl3 and cl4 sites form clusters which are termed as cl1, cl2, cl3 and cl4.  A unit cell contains 1 cl1, 9 cl2, 6 cl3, and 9 cl4 [see fig.~\ref{unit32}(b)]. Inter-layer coupling within these clusters are $t_\perp$, $0.557 t_\perp$,  $0.173t_\perp$, and $0.096 t_\perp$ respectively. Ncl sites form ncl clusters which feel very small inter-layer coupling. Lattice vectors are given by ${\bf{a_1}}=(7 \sqrt{3}/2, 9/2)a$ and ${\bf{a_2}}=(-4 \sqrt{3}, 3 )a$ where a is the lattice distance. We choose $a=1$ in our calculation for simplicity.
\subsection{Different Bose-glass phase}
\begin{figure}[!htbp]
	\centering
	\includegraphics[width=0.45\textwidth, clip=true]{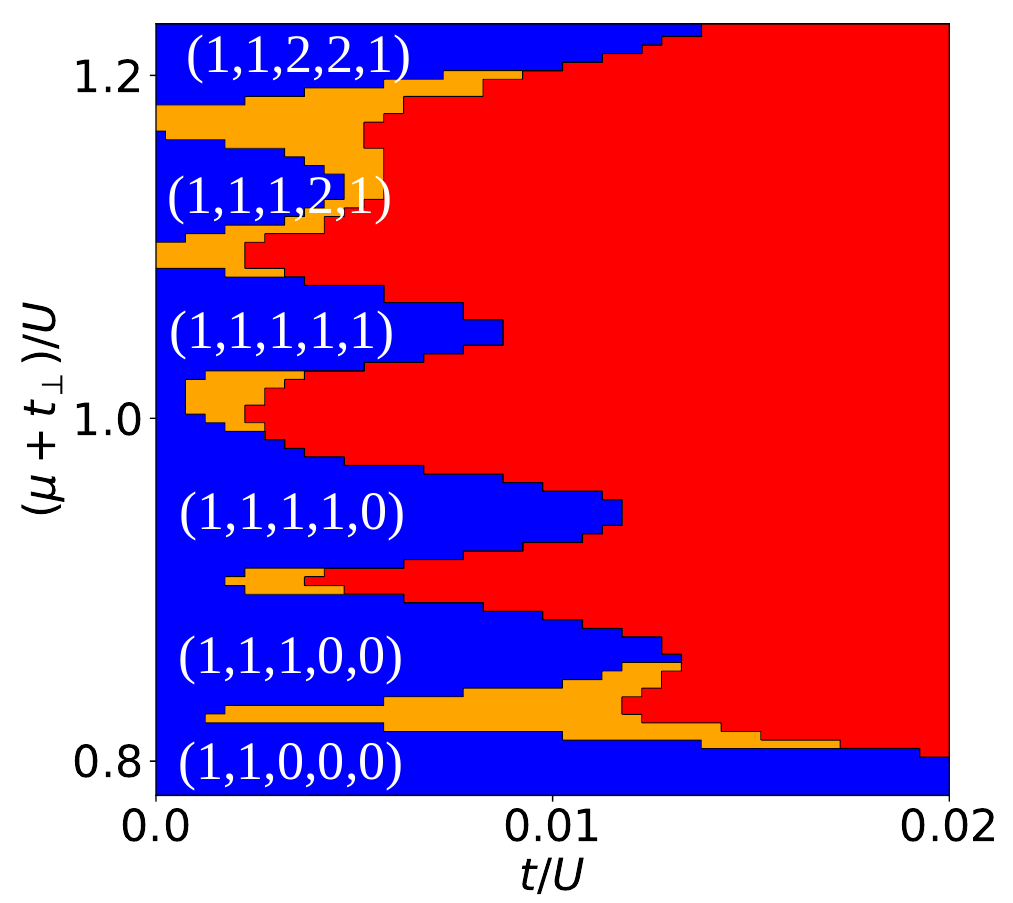}	 
	\caption{ Ground state phase diagram for $\theta=\theta(3,2)$, $l_0=0.15a$, $t_\perp=U$, and $V_\perp=4U$. Insulating Mott-like phases are indicated in blue, SF phases in red, and BG-like phases in yellow.
The Mott-like phases are labeled 
in the form $(N_1, N_2, N_3, N_4, N_5)$, where $N_c$ is the population of cluster $c$ with $c=1,2,3,4$~(see Fig.~\ref{unit32}). $N_5$ correspond to number of particle in ncl site. }
	\label{b_mu_t}
\end{figure}

Figure ~\ref{b_mu_t}~(a) shows the ground state phase diagram for $t_\perp=U$, and  $V_\perp=4U$. The Mott-like phases~(indicated in blue) are characterized by an integer population $N_c$ of the different cluster types. The population in those clusters can be different leading to two different insulating region: Mott phase where number of particle in each site is same, and density wave phase characterized by different number of particles in the sites.

We denote these phases in the form $(N_1, N_2, N_3, N_4, N_5)$ where $N_i$ denote number of particle in i-th cluster site ($i=1,2,3,4$) and $N_5$ correspond to number of particle in ncl site. Note that $N_1, N_2, N_3, N_4$ are number of particle in a cluster composed of two sites while $N_5$ denotes number of particle in a single ncl site. At low chemical potential $\mu>-t_\perp$, the lattice is first filled 
with one particle in each cluster $1$, due to the strong inter-layer hopping rate in these clusters. With the increase of the chemical potential, other clusters get filled, starting with cluster $2$. The transition between the $(1,1,0,0,0)$ and $(1,1,1,0,0)$ phases occurs at low $t/U$ via an intermediate phase, presented in Fig.~\ref{b_mu_t}~(b), in which the cl1 and cl2 sites have unit filling, 
but clusters $3$ form ring-like mobility islands. These islands remain isolated from the rest of the lattice meaning that particle can hop between sites within the island of superfluid sites but percolation is not possible through the whole lattice. As a result the system is in a BG-like phase~(indicated in yellow), with $P=0$ but $F>0$. 

At larger $t/U$ the coupling with clusters $3$ eventually results in a percolating network of clusters $2$ and $3$, and hence the system enters the SF phase~(red). Larger values of the chemical potential result in a non-trivial series of Mott-like phases, in which the clusters with smaller inter-layer interaction are filled with more number of particles. Thus filling is not necessarily sequential when chemical potential is increased. In absence of intra-layer coupling ($t=0$), mobility between the sites is possible because of inter-layer hopping, explaining the absence of Mott phases at $t/U=0$ when $(\mu+t_\perp)/U\simeq 1.1,\,1.18$. For single layer of periodic lattice, the width of the successive Mott lobes decreases monotonically with increasing chemical potential~\cite{freericks1994phase}, this is not the case in moir\'e case. This behavior can be attributed to the inhomogeneous distribution of particles across the sites, which originates from the intrinsic spatial inhomogeneity of the inter-layer couplings.

\begin{figure}[!htbp]
	\centering
    \includegraphics[width=0.50\textwidth, clip=true]{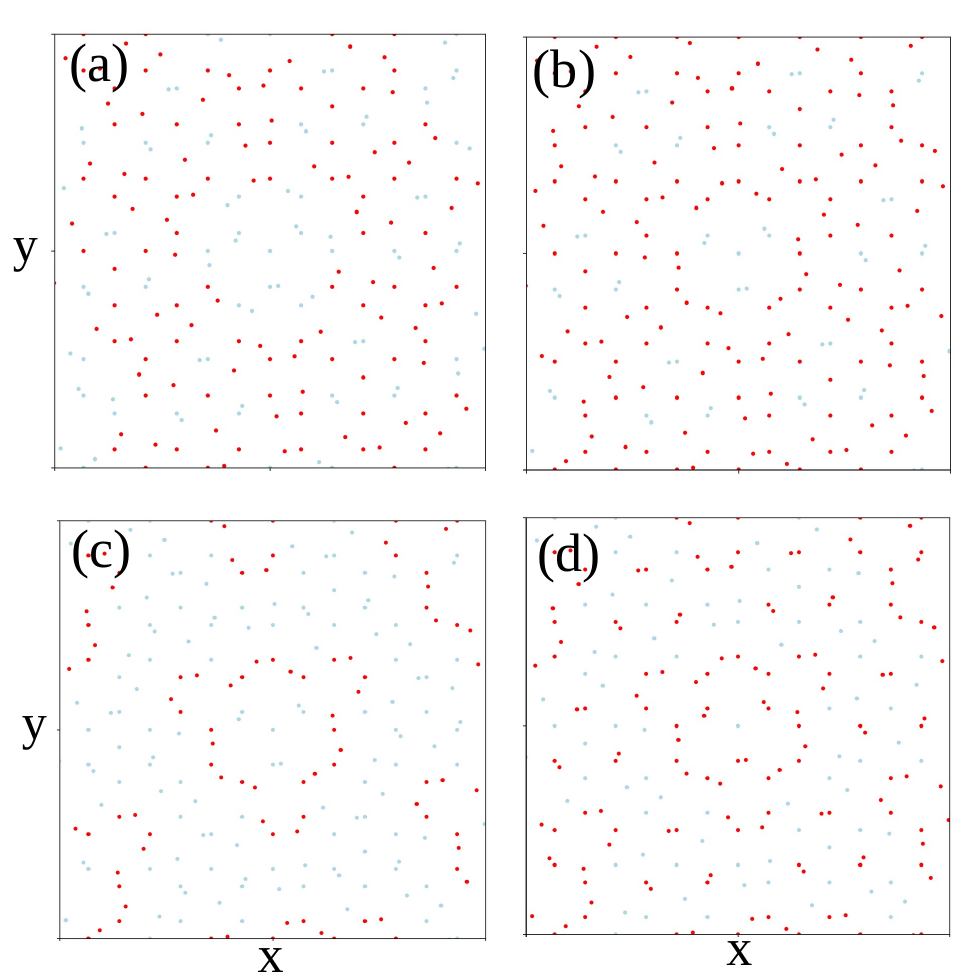}	
	\caption{ Distribution of sites with $S=1$~(red) and $S=0$~(light blue) characteristic of the BG-like phase. The parameters are: (a) $\mu=0.0$, $t=0.002U$, (b)$\mu=0.0$, $t=0.008U$, (c)$\mu=0.10U$, $t=0.002U$, (d)$\mu=-0.17U$, $t=0.010U$. For all of them, we choose: $t_\perp=U$, $V_\perp=4U$, $l_0=0.15$ .
	}
	\label{b_xy}
\end{figure}

We put a table in the Appendix showing the conditions to have Bose Glass phase in the system. This is based on the analysis of how the sites in cluster (and non-cluster) are connected to the sites of other cluster (or non-cluster) by intra-layer and inter-layer hopping [see fig.~\ref{unit32}]. We find two important conclusions from this analysis. Firstly, with same number of sites being superfluid, 
either BG-like or superfluid phase can appear in the system depending on the possibility of percolation. Secondly, an increase in the fraction of superfluid sites does not necessarily enhance global superfluidity and can instead drive the system toward a BG-like phase. This counterintuitive behavior is a distinctive feature of the moir\'e structure formed by the hexagonal lattice.

Distribution of sites for different BG-like and SF phases with $t_\perp=U$, $V_\perp=4U$ are shown in fig.~\ref{b_xy}. We see first what happens at zero chemical potential $\mu=0.0$. In (a) cl4 and ncl sites are SF for small intra-layer hopping strength $t=0.002U$ where $F=0.579$ and overall percolation is not possible. With the increase of intra-layer hopping, cl3 sites gain superfluidity which allows overall percolation in the system even though only $73.7\%$ of the total sites are SF for $t=0.008U$ [see fig.~\ref{b_xy}(b)]. Changing chemical potential to $\mu=0.10U$, we see that with small intra-layer coupling $t=0.002U$ only cl3, cl4 sites gain superfluidity for where again a different BG-like phase arises where cl3, cl4 sites form islands within insulating sea formed by rest of the sites[ see fig.~\ref{b_xy}(c)]. For $\mu=-0.17U$, cl2, cl3, cl4 sites are SF at $t=0.01U$ giving rise to another BG-like phase where $F=0.632$ [fig.~\ref{b_xy}(d)]. This shows how combination of intra-layer and inter-layer coupling along with variation of chemical potential leads to rich landscape of various types of BG-like phases where different group of sites form SF islands within insulating region formed by rest of the sites. Many types of BG-like phases are possible in hexagonal moir\'e lattice which is absent in the square geometry because of presence of ncl sites alongwith cl sites in an unit cell of hexagonal case.

\subsection{Multiple superfluid-insulator transition}
\begin{figure}[!htbp]
	\centering
    \includegraphics[width=0.44\textwidth, clip=true]{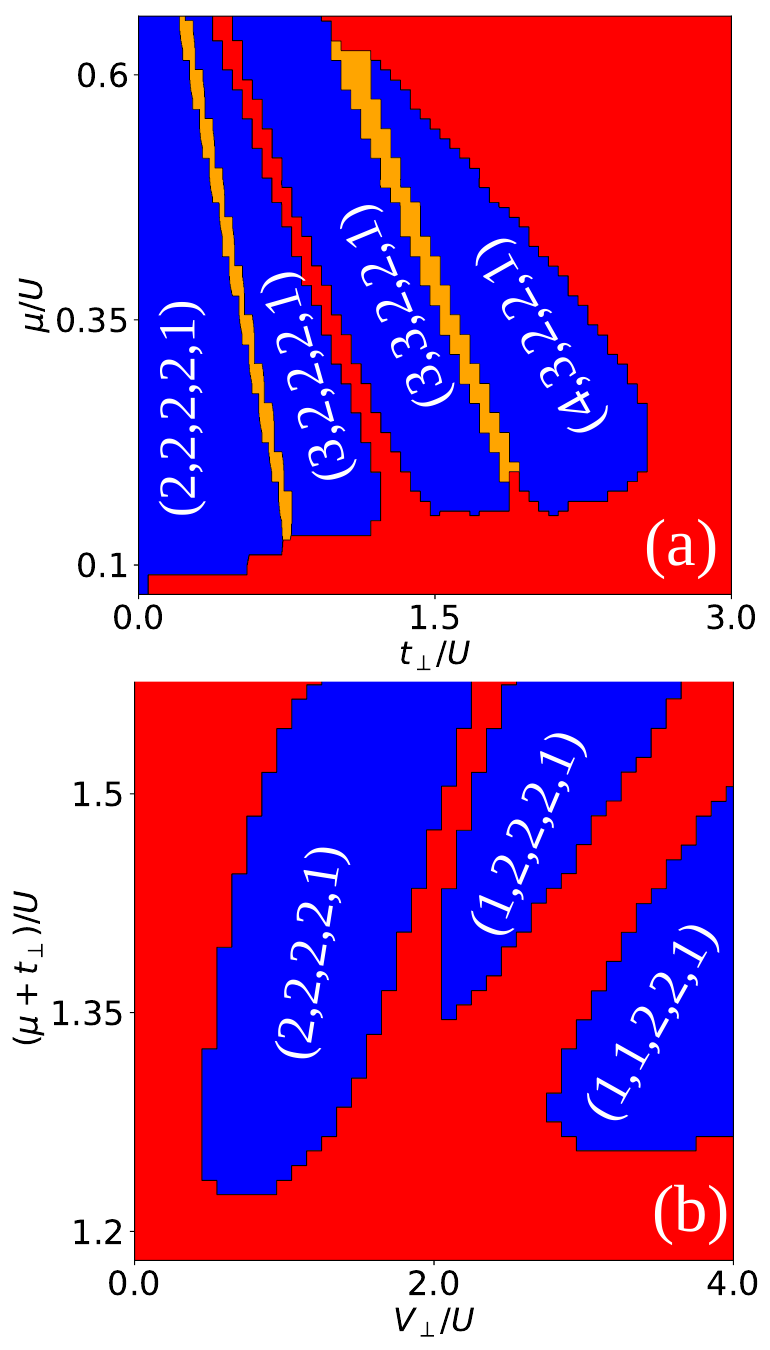}	
	\caption{Phase diagram in (a)$\mu-t_\perp$ space and (b) $\mu-V_\perp$ space for $\theta(3,2)$ with $l_0=0.15$. We choose $t=0.01 U$, $V_\perp=0$ in (a) and $t=0.02 U$, $t_\perp=U$ in (b).
	}
	\label{b_mu_tp}
\end{figure}

 We present the ground state phase diagram in $\mu-t_\perp$ space for $t=0.01 U$, and $V_\perp=0$ in figure ~\ref{b_mu_tp}~(a). As we increase $t_\perp$, different clusters achieve superfluidity at different chemical potential giving rise to a very rich phase diagram in $\mu-t_\perp$ space. 

\begin{figure}[!htbp]
	\centering
    \includegraphics[width=0.5\textwidth, clip=true]{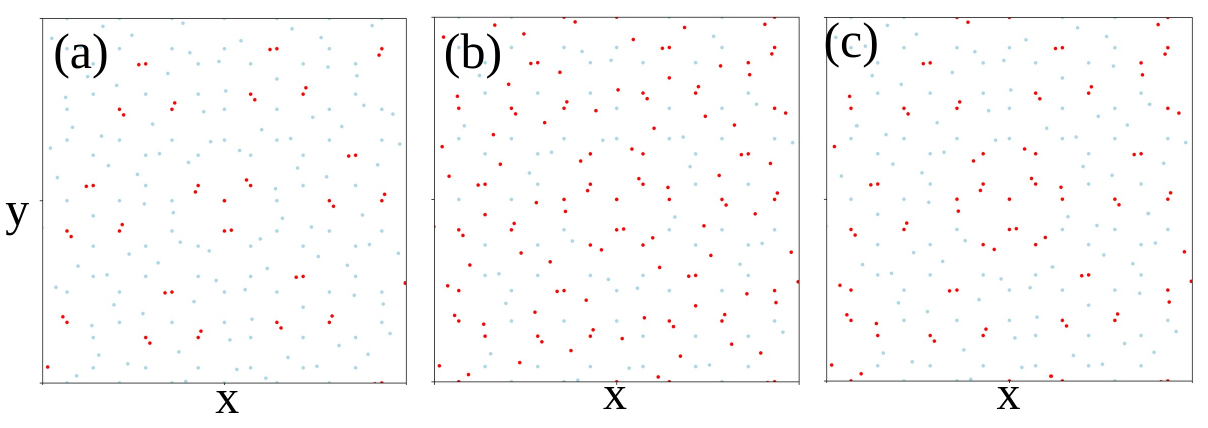}	
	\caption{ Distribution of sites with $S=1$~(red) and $S=0$~(light blue) characteristic of the BG-like phase. The parameters are: (a) $t_\perp=0.5U$, (b) $t_\perp=0.9U$, (c)$t_\perp=1.5U$. For all of them, we choose: $V_\perp=0$, $\mu=0.4U$, $t=0.01U$, $l_0=0.15$.
	}
	\label{b_xy_tp}
\end{figure}

For $t_\perp=V_\perp=0$, the system is essentially a single layer of hexagonal lattice and hence we expect uniform population in the sites. This is the case of Mott lobe $(2,2,2,2,1)$ shown in fig.~\ref{b_mu_tp}(a). This Mott phase survives in presence of small inter-layer coupling as long as interaction strength $U$ remains dominant.  With the increase of $t_\perp$, the clusters with stronger inter-layer coupling tends to have more number of particles and hence we see transition to a Mott phase $(3,2,2,2,1)$ via a BG-like phase in between. Here cl1 and cl2 sites are superfluid while all other sites are insulating, thus particle can not percolate throughout the system [see fig.~\ref{b_xy_tp}(a)]. With further rise in $t_\perp$, all the sites become SF except cl4 sites which leads to possibility of percolation in the system [see fig.~\ref{b_xy_tp}(b)]. We see another BG-like phase with further increase of $t_\perp$ where cl1, cl2 and cl3 sites gain superfluidity forming superfluid islands within insulating regions [see fig.~\ref{b_xy_tp}(c)].

The phase diagram in $\mu-V_\perp$ space for $t=0.02 U$, and  $t_\perp=U$ is shown in fig.~\ref{b_mu_tp}~(b). Due to repulsive nature of inter-layer interaction, the clusters having strong $V_\perp$ are less populated. This leads to the appearance of several Mott lobe when $V_\perp$ is varied. Interestingly the combination of inter-layer coupling and interaction lead to Mott phase $(2,2,2,2,1)$ where every site is populated with 1 particle. 
This cluster-selective transition mechanism is a distinctive consequence of the moir\'e structure and provides a new route to controlling spatially inhomogeneous quantum phases in optical potentials. The emergence of multiple re-entrant insulator–superfluid transitions upon tuning solely the inter-layer coupling or inter-layer interaction is a distinctive hallmark of the moir\'e structure.


\section{Conclusions}
\label{sec:Conclusions}

Cold atoms in twisted-bilayer hexagonal optical lattices provide a versatile platform for exploring the interplay between interactions and twisted geometry, owing to their exceptional tunability of system parameters, which is typically unavailable in solid-state realizations. Our results uncover a rich and highly nontrivial ground-state physics governed by the competition between inter-layer and intra-layer hopping and interactions.
 
The spatial inhomogeneity of the inter-layer hopping induces the formation of strongly coupled two-site clusters, which we account for using a specifically tailored cluster Gutzwiller approach. In absence of interaction, all the bands can be flattened arbitrarily by changing gaussian width of the inter-layer coupling. At commensurate twist angles, corresponding to periodic moir\'e lattices, these clusters organize into regular families characterized by distinct inter-layer couplings. Their formation gives rise to a rich variety of Mott-like insulating phases. Remarkably, even in clean periodic lattices, Bose-glass-like phases can emerge, in which particles remain mobile within isolated superfluid islands embedded in a Mott-like insulating background, without establishing global superfluidity.

Increasing the fraction of superfluid sites can, counterintuitively, suppress global superfluidity and drive the system into a BG-like phase, a distinctive feature of hexagonal moir\'e lattices. Moreover, multiple insulator–superfluid transitions can be induced by tuning either the inter-layer hopping or the inter-layer interaction. While we have focused on the ground-state properties of clean periodic systems, we anticipate that aperiodic lattices arising from incommensurate twist angles will host an even richer variety of emergent phases. This will be presented elsewhere.

 \acknowledgments{ We acknowledge support of the Deutsche Forschungsgemeinschaft (DFG, German Research Foundation) under Germany's Excellence Strategy -- EXC-2123 Quantum-Frontiers -- 390837967.}

\appendix
\section{Appendix}    

\begin{widetext}

We put a table showing the conditions when it is possible to have Bose Glass phase for twist angle $\theta(3,2)$. This is based on the analysis of how the sites in the clusters are connected to the sites of different cluster by intra-layer or inter-layer hopping [see fig.~\ref{unit32}].
The cl1 sites are only connected to cl2 sites by intra-layer hopping t. 6 cl2 sites (at the corner of unit cell) can couple only to the ncl sites while 3 cl2 sites (in the middle of unit cell) are connected to both cl1 and cl3 sites. Particles from cl3 sites can hop to cl4, cl2, and ncl sites. Cl4 sites are connected to ncl, cl4, and cl3 sites. 

From the table, we observe that for the same value of $(F=0.605)$, the system can exhibit either a BG-like phase or a superfluid phase, depending on whether the superfluid sites form a percolating cluster across the entire system. More interestingly overall superfluidity is possible with only cl2 and ncl sites being superfluid where $(F=0.58)$. Surprisingly the system remains in the BG-like phase even when the fraction of superfluid sites increases to $\sim 66\%$ (F=0.66). This counterintuitive behavior is a distinctive feature of the moir\'e structure formed by the hexagonal lattice, where an increase in the fraction of superfluid sites does not necessarily enhance global superfluidity and can instead drive the system toward a BG-like phase.

\begin{table*}[t]
\centering
\begin{tabular}{|c|c|c|c|c|}
\hline
Site & \textbf{BG Phase} & superfluid fraction (F) & \textbf{Superfluid} \\
\hline
cl1 &  \ding{55} & 2/76 = 0.026 &  \ding{55} \\
\hline
cl2  & \ding{55} & 18/76 = 0.237 &  \ding{55}  \\
\hline
cl3 & \ding{55} &  12/76 = 0.158 &  \ding{55}  \\
\hline
cl4  & \ding{51} & 18/76 = 0.237 &  \ding{55} \\
\hline
ncl & \ding{55} & 26/76 = 0.342 &  \ding{55} \\
\hline
cl1 + cl2 &   \ding{51} & 20/76 = 0.263 &  \ding{55} \\
\hline
cl1 + cl3 &  \ding{55} & 14/76 = 0.184 & \ding{55} \\
\hline
cl1 + cl4  &  \ding{51} & 20/76 = 0.263 &  \ding{55} \\
\hline
cl1 + ncl &  \ding{55} & 28/76 = 0.368 &  \ding{55} \\
\hline
cl2 + cl3 &  \ding{51} & 30/76 = 0.395  &  \ding{55} \\
\hline
cl2 + cl4  &  \ding{55} & 36/76 = 0.474 &  \ding{55}  \\
\hline
cl2 + ncl &  \ding{55} & 44/76 = 0.579 &  \ding{51}  \\
\hline
cl3 + cl4 &  \ding{51} & 30/76 = 0.395 &  \ding{55}   \\
\hline
cl3 + ncl  &  \ding{51} &  38/76 = 0.500 &  \ding{55} \\
\hline
cl4 + ncl &  \ding{51} & 44/76 = 0.579 &  \ding{55}  \\
\hline
cl1 + cl2 + cl3 &  \ding{51} & 32/76 = 0.421 &  \ding{55}  \\
\hline
cl1 + cl2 + cl4 &  \ding{51} &  38/76 = 0.500 &  \ding{55} \\
\hline
cl1 + cl2 + ncl &  \ding{55} &  46/76 = 0.605 &  \ding{51}\\
\hline
cl1 + cl4 + ncl &  \ding{51} &  46/76 = 0.605 &  \ding{55} \\
\hline
cl1 + cl3 + ncl &  \ding{51} &  40/76 = 0.526 &  \ding{55} \\
\hline
cl2 + cl3 + cl4  &  \ding{51} & 48/76 = 0.632 &  \ding{55}  \\
\hline
cl2 + cl3 + ncl &  \ding{55} & 56/76 = 0.737 &  \ding{51}   \\
\hline
cl2 + cl4 + ncl &  \ding{55} & 62/76 = 0.816 &  \ding{51}   \\
\hline
cl3 + cl4 + ncl &  \ding{55} & 56/76 = 0.737 &  \ding{51}   \\
\hline
cl1 + cl2 + cl3 + cl4  &  \ding{51} & 50/76 = 0.658 &  \ding{55} \\
\hline
\end{tabular}
\end{table*}

\end{widetext}

\bibliography{Interacting-TBG}

\end{document}